\documentclass[trackchanges, twocolumn]{aastex701}
\usepackage{comment}
\usepackage{amsmath} 
\usepackage{bm}
\usepackage{mathrsfs}
\usepackage{subcaption}
\usepackage{afterpage}
\usepackage{placeins}

\begin{document}

\title{Late Radio Flares from Tidal Disruption Jets as Probes of Magnetized Disks and Black Hole Spin}

\author[orcid=0009-0000-1257-5133]{Rin Oikawa}
\affiliation{Astronomical Institute, Graduate School of Science, Tohoku University, Sendai 980-8578, Japan}
\email[show]{oikawa.rin@astr.tohoku.ac.jp} 

\author[orcid=0000-0003-2477-9146]{Yuri Sato}
\affiliation{Astronomical Institute, Graduate School of Science, Tohoku University, Sendai 980-8578, Japan}
\email[show]{yuri@astr.tohoku.ac.jp}

\begin{abstract}
The physical origin of late-time radio flares in tidal disruption events (TDEs) remains unclear. 
In this Letter, we investigate whether these flares can be explained by relativistic jets powered by the 
Blandford--Znajek mechanism as the accretion flow transitions to a geometrically thick hard state.
We find that jets associated with magnetically arrested disks (MADs) can reproduce the observed peak radio 
luminosities.
In this state, quasi-periodic magnetic flux eruptions mediated by 
magnetic reconnection can produce multiwavelength flares with 
characteristic durations of $\sim10^3\,\mathrm{s}$, providing 
an opportunity to test our MAD jet scenario. 
We further propose a method to constrain BH spins $a$ by combining observations of late-time radio emission and flares associated with magnetic flux eruptions. Applying this diagnostic to AT~2019teq, we obtain a lower limit of $a\gtrsim0.5$.
\end{abstract}


\section{Introduction}\label{Introduction}

\begin{figure*}
\centering
\includegraphics[width=1.0\textwidth]{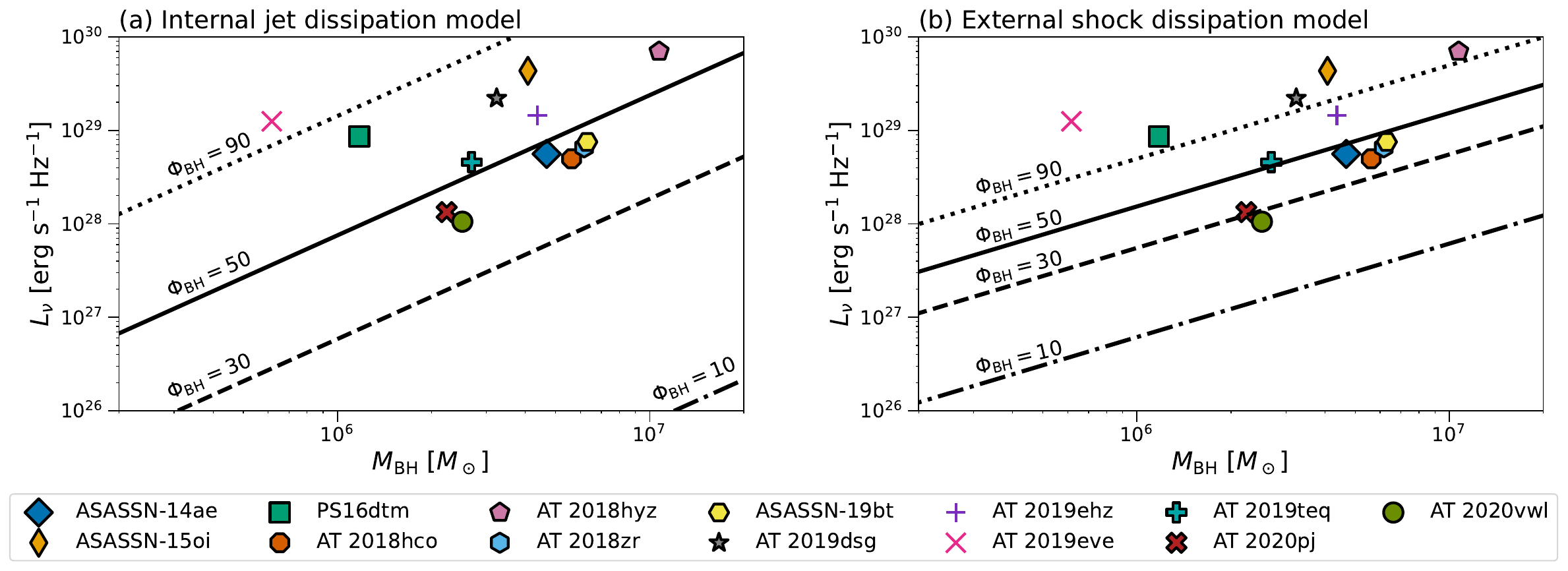}
\vspace{-0.6cm}
\caption{Comparison between the observed late-time radio luminosities of TDEs and the predictions of radio emission from late-launched BZ jets. The observational data for each TDE are taken from the references listed in Appendix~\ref{sec:ref}.
The vertical axis shows the specific luminosity $L_\nu$, while the horizontal axis shows the BH mass $M_{\rm BH}$. 
Panel (a) shows the internal jet dissipation model, with $f_{\rm rad}=0.1$, $\dot{m}=0.03$, $a=1$, and $r_{\rm em}=10^4\,r_g$, while panel (b) represents the external shock model, with $f_{\rm radio}=10^{-5}$, $\dot{m}=0.03$, $a=1$, and $\kappa=0.053$, evaluated at $\nu=5\,{\rm GHz}$. 
In both panels, the black lines represent different values of the dimensionless magnetic flux $\Phi_{\rm BH}$: dotted, 90; solid, 50; dashed, 30; and dot-dashed, 10.
Both models can reproduce the observed radio luminosities for $\Phi_{\rm BH}\sim30$--$90$, consistent with the MAD state.
}
\label{fig:MAD}
\end{figure*}

Tidal disruption events (TDEs) provide an opportunity to study the evolution of accretion flows and outflows around supermassive black holes (BHs) \citep{Rees1988,EK1989,Tchekhovskoy2014,Sato2026}.
Recent observations have revealed that some optically discovered 
TDEs brighten at radio wavelengths hundreds of days to several 
years after discovery, reaching peak radio luminosities of 
$\sim10^{38}$--$10^{39}\,\mathrm{erg\,s^{-1}}$ 
\citep[e.g.][]{Cendes2023}.
\citet{Alexander2026} suggested that some of these late-time 
radio flares may originate from outflows launched as the 
accretion flow transitions to a geometrically thick, radiatively inefficient hard state at an accretion rate 
of $\dot{M}\sim0.03\,\dot{M}_{\rm Edd}$, 
where $\dot{M}_{\rm Edd}$ is the Eddington accretion rate.

Such a state transition may launch either a nonrelativistic disk wind or a relativistic jet \citep[e.g.][]{Giannios2011,Velzen2011,Tchekhovskoy2014,Goodwin2026,Sato2025}.
Disk winds from hot accretion flows can be driven by thermal pressure gradients and magnetocentrifugal forces \citep{Blandford1982,Yuan2015,Mosallanezhad2016}.
Assuming a BH mass of $M_{\rm BH}\sim10^6$--$10^7\,M_\odot$, 
a wind mass-loss rate of $\dot{M}_w\approx0.01\,\dot{M}_{\rm Edd}$, 
and a wind velocity of $v_w\approx0.1c$, the kinetic power 
of the wind is estimated to be 
$L_{\rm kin}=\dot{M}_w v_w^2/2\sim10^{39}$--$10^{40}\,\mathrm{erg\,s^{-1}}$.
Explaining the observed radio luminosities with such a wind would therefore require a high efficiency of converting its kinetic power into radio emission.
In contrast, relativistic jets in BH systems with hot accretion flows can be powered by the extraction of BH rotational energy through the Blandford--Znajek (BZ) mechanism \citep{Blandford1977,Komissarov2004,McKinney2004,Tchekhovskoy2011,Porth2019,Toma2025}.
Such jets can carry substantially more power than disk winds and thus represent a promising candidate for the origin of late-time radio flares.

In this Letter, we investigate whether delayed BZ jets can account for late-time radio flares in TDEs and show 
that the observed radio luminosities can be reproduced when 
the BH accretion flow is in a magnetically arrested 
disk (MAD) state.
In this state, large-scale magnetic flux eruptions mediated 
by magnetic reconnection can produce detectable multiwavelength 
flares, providing a means of testing the BZ jet scenario. We also propose a method to constrain BH spins by combining observations of late-time radio emission and these flares.
Throughout this Letter, we use the notation $Q_x\equiv Q/10^x$ for quantities expressed in cgs units, except for the BH mass, for which $M_{{\rm{BH}},x}\equiv M_{\rm BH}/(10^x\,M_\odot)$, and the emission radius, for which $r_{{\rm em},x}\equiv r_{\rm em}/(10^x\,r_g)$, where $r_g\sim2\times10^{1
2}\,M_{\rm BH,7}\,{\rm cm}$ is the gravitational radius.

\section{Radio Flares Driven by Delayed Jets} 
\label{sec:radio}

When the mass accretion rate decreases to 
$\dot{m}\equiv\dot{M}/\dot{M}_{\rm Edd}\lesssim0.03$, 
the accretion disk transitions to a geometrically thick, radiatively inefficient accretion flow (RIAF) 
\citep{Narayan1995,Esin1997,Ohsuga2009,Yuan2014}. The RIAF efficiently advects magnetic flux toward the BH, 
forming a magnetosphere \citep{Tchekhovskoy2011,McKinney2012}. 
In this magnetosphere, the BZ mechanism extracts the rotational 
energy of the BH through magnetic field lines and transports 
it outward as Poynting flux. The magnetic field of the BH magnetosphere acts as a barrier that prevents plasma from the disk wind from entering the magnetosphere. 
Therefore, continuous plasma loading into the magnetosphere is required to sustain a steady plasma outflow along the jet. 
One promising mechanism for plasma loading is $e^{\pm}$ pair production by high-energy photons generated through magnetic reconnection near the BH \citep{Kimura2022,Kuze2024,Oikawa2026a,Oikawa2026c,Oikawa2026b}. 
The injected plasma is accelerated by the Lorentz force associated with the electromagnetic fields arising from the BZ mechanism and collimated by the external pressure of geometrically thick accretion flow, thereby forming a relativistic jet \citep{Lyubarsky2009,Komissarov2009}.

\begin{figure*}
\centering
\includegraphics[width=0.85\textwidth]{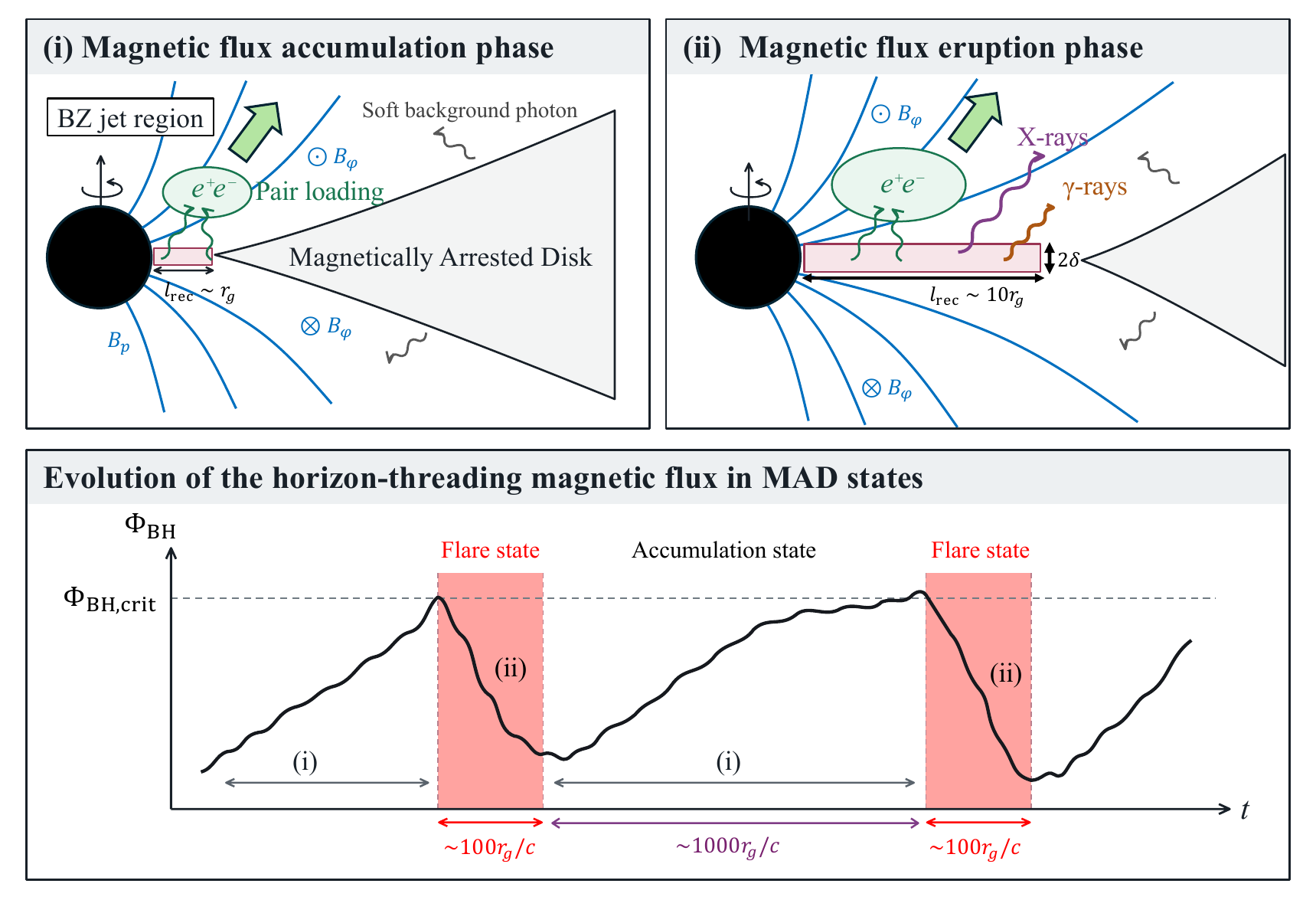}
\vspace{-0.3cm}
\caption{Schematic illustration of the two stages of magnetic flux evolution in the MAD state.
The upper panel shows the physical picture of (i) the reconnection-regulated accumulation phase, in which matter accretes onto the BH while magnetic reconnection regulates the accumulation of magnetic flux near the BH, and 
(ii) the magnetic-flux-eruption phase, in which large-scale magnetic reconnection expels the magnetic flux from the horizon. The lower panel shows the corresponding temporal evolution of the magnetic flux threading the horizon $\Phi_{\rm BH}$. Plasma loading into the jet can occur during both phases.}
\label{fig:Flux_Eruption}
\end{figure*}

The relativistic jet can produce radio emission through two possible mechanisms:
\begin{enumerate}
\item[(a)] \textit{Internal dissipation model.---} Internal energy dissipation within the jet during its propagation produces synchrotron emission from accelerated particles \citep{Velzen2011}.
The radio luminosity in this mechanism depends on the number of particles injected into the jet. Based on the plasma-loading mechanism via magnetic reconnection \citep{Oikawa2026c}, the specific synchrotron luminosity can be estimated as 
\begin{eqnarray}
L_\nu &\sim& 9\times10^{28}
x_H^{-2.8}f_{\rm rad,-1}
r_{{\rm em},4}^{-1} \notag \\
&&\times M_{{\rm BH},7}^{3/2}
\dot{m}_{-1.5}^{5/2}
\Phi_{{\rm BH},1.7}^{5}
\ {\rm erg\,s^{-1}\,Hz^{-1}},
\label{eq:Lnu}
\end{eqnarray}
where $f_{\rm rad}$ is a correction factor accounting for 
both the fraction of particles contributing to the emission 
and the attenuation due to synchrotron self-absorption, $x_H=1+\sqrt{1-a^2}$ is the dimensionless horizon radius, $a$ is the dimensionless spin parameter, $\Phi_{\rm BH}$ is the dimensionless magnetic flux threading the horizon, and $r_{\rm em}$ is the emission radius.

\item[(b)] \textit{External shock model.---}
The jet interacts with the surrounding medium and drives external 
shocks, where accelerated particles produce synchrotron emission 
\citep[e.g.][]{Giannios2011,Beniamini2023,Sfaradi2023,Sato2024,Sato2025}.
The radio luminosity in this model depends on the energy transferred 
from the jet to the external shocks and the efficiency of its conversion into radiation.
The BZ jet power is given by \citep{Tchekhovskoy2010,Tchekhovskoy2011}
\begin{equation}
L_{\rm BZ} = \frac{\kappa}{4\pi} \left(\frac{\Omega_H r_g}{c} \right)^2 \Phi_{\rm BH}^2 f(\Omega_H)\dot{M}c^2,
\end{equation}
where $f(\Omega_H)=1+1.38(\Omega_H r_g/c)^2-9.2(\Omega_H r_g/c)^4$, $\Omega_H=ac/(2r_h)$ is the angular velocity of the horizon, and $\kappa$ is a magnetic geometry factor. Denoting the conversion efficiency of the jet power into radio emission by $f_{\rm radio}$\footnote{The conversion efficiency of jet power into radio emission is generally low across various BH jets. The radio conversion efficiency is estimated to be $f_{\rm radio}\sim10^{-5}$--$10^{-4}$ for AGN jets \citep{Willott1999,Liu2006,Merloni2007,Godfrey2016}, gamma-ray burst jets \citep{Chandra2012,Zhang2021}, and jetted TDEs \citep{Berger2012,Zauderer2013}.}, the specific luminosity at frequency $\nu$ can be expressed as
\begin{equation}
\label{eq:external}
L_{\nu}\approx f_{\rm radio} L_{\rm BZ}/\nu\propto f_{\rm radio}M_{\rm BH}\dot{m}\Phi_{\rm BH}^2\nu^{-1}.
\end{equation}
\end{enumerate}
Whether the dominant emission mechanism depends on the jet power and the properties of the surrounding medium \citep{Porth2015,Bromberg2016,Tchekhovskoy2016}.
In this study, we apply these two scenarios to the late-time radio flares in TDEs and investigate whether they can reproduce the observed peak radio luminosities. For both models, we adopt $a\sim1$ and $\dot{m}=0.03$. In the internal dissipation model, $f_{\rm rad}=0.1$ is assumed and the characteristic emission radius is taken to be $r_{\rm em}\sim10^4\,r_g$ as inferred from an equipartition analysis \citep{Cendes2023}. In the external shock model, the parameters are set to $f_{\rm radio}=10^{-5}$ and $\kappa=0.053$.

Figure~\ref{fig:MAD} compares the predicted specific radio luminosity $L_\nu$ as a function of $M_{\rm BH}$ for different values of $\Phi_{\rm BH}$ with observations of 13 TDEs exhibiting late-time radio flares. 
We select TDEs with radio flares peaking at $\gtrsim400$~days after discovery and reaching luminosities of $L_\nu\gtrsim1\times10^{28}\,{\rm erg\,s^{-1}\,Hz^{-1}}$,  for which BH masses have been estimated (see Appendix~\ref{sec:ref}). 
Panel (a) shows the results for the internal jet dissipation model, while panel (b) shows those for the external shock model.
For the external shock model, the specific luminosity is evaluated at $\nu=5\,{\rm GHz}$.
In both models, the predicted radio luminosity increases steeply with $\Phi_{\rm BH}$, and the observed radio luminosities are broadly reproduced for $\Phi_{\rm BH}\sim30$--$90$. These results suggest that late-time radio flares in TDEs 
are likely powered by jets launched from spinning BHs in 
the MAD state \citep{Tchekhovskoy2011,Ripperda2022}, with both dissipation models capable of 
reproducing the observed radio luminosities.
Future very long baseline interferometry observations may 
help distinguish between the two dissipation scenarios by 
resolving the spatial structure of the radio-emitting outflow 
\citep{Yang2016,RomeroCanizales2016,Matsumoto2026}.

\begin{figure}
\centering
\includegraphics[width=0.45\textwidth]{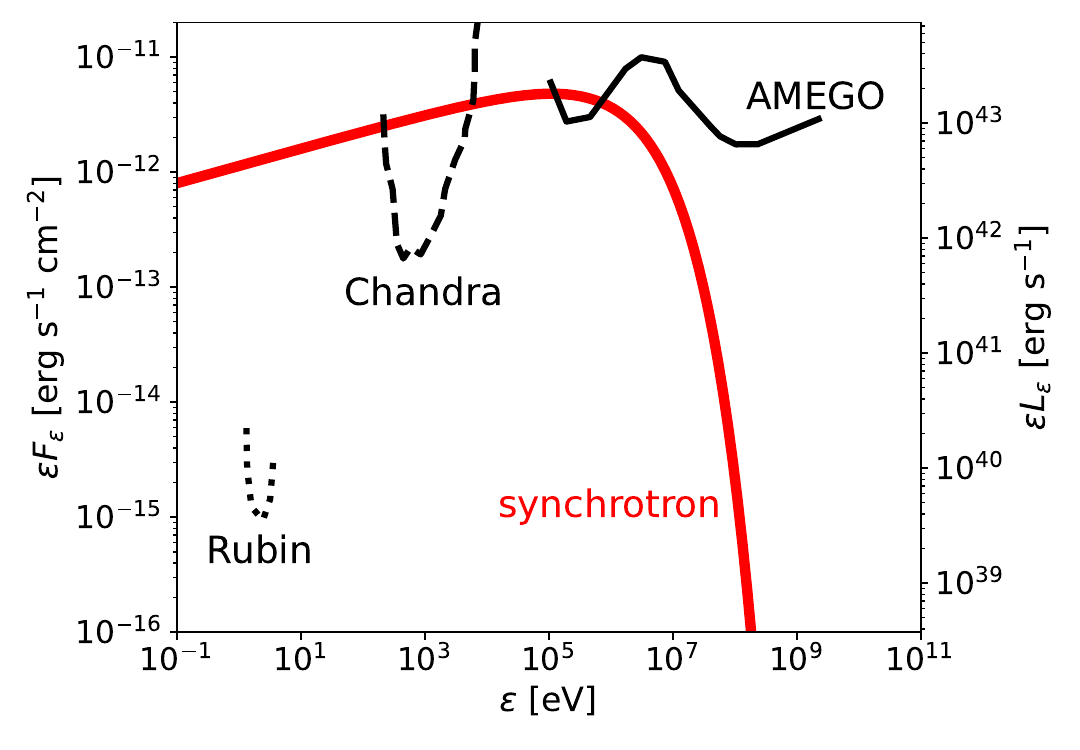}
\vspace{-0.4cm}
\caption{Predicted SED of the flare associated 
with a magnetic flux eruption in the MAD state.
The adopted parameters are $M_{\rm BH}=10^{7}\,M_\odot$, 
$\dot{m}=0.03$, $p=2.7$, $f_l=10$, and $\beta_{\rm rec}=0.1$.
The left and right vertical axes show the observed flux at $z=0.04$ 
and the corresponding luminosity, respectively.
The red solid line represents the predicted synchrotron spectrum.
The black solid, dashed, and dotted curves show the sensitivity 
limits of AMEGO ($10^6$~s; \citet{AMEGO2019}), 
Chandra ($5\times10^3$~s; \url{https://chandra.harvard.edu}), 
and Rubin (30~s; \url{https://www.lsst.org}), respectively.
} 
\label{fig:SED}
\end{figure}

\section{Multiwavelength Flares in the MAD State}
\label{sec:multi}

Recent high-resolution simulations have revealed that magnetic flux accumulation and eruption occur quasi-periodically in MADs \citep{Ripperda2022,Sridhar2025,Chow2026,Figueiredo2026}. Figure~\ref{fig:Flux_Eruption} schematically illustrates this magnetic flux cycle.
During the flux accumulation phase ($\sim10^3\,r_g/c\sim 5\times10^4M_{\rm BH,7}\;{\rm s}$), the accretion flow carries magnetic flux toward the BH, while intermittent magnetic reconnection regulates its accumulation. Once sufficient magnetic flux has accumulated, a magnetic flux eruption mediated by magnetic reconnection occurs within the BH magnetosphere and lasts for $\sim100\,r_g/c\sim5\times10^3M_{\rm BH,7}\,{\rm s}$. The characteristic length of the current sheet is $l_{\rm rec}\sim10\,r_g$.
Our analytical result in Appendix~\ref{Appendix:FLux_Eruption} 
shows that magnetic flux eruptions occur for $\Phi_{\rm BH}\gtrsim30$, suggesting that TDEs exhibiting late-time radio emission may experience such eruptions.
During the flux eruption phase, the magnetic energy dissipated through magnetic reconnection can be converted into radiation, potentially producing high-energy flares \citep{Kimura2022,Hakobyan2023,Hakobyan2025}.
Assuming that the magnetic field strength decreases with radial distance from the BH as $B=B_H(r/r_g)^{-1}$, we evaluate the magnetic energy dissipation rate at the midpoint of the reconnection region $r_{\rm rec}\simeq5\,r_g$ as
\begin{equation}
\begin{aligned}
L_{\rm rec}&=2l_{\rm rec}^{2}\beta_{\rm rec}c\frac{B^{2}}{8\pi}&\\
&\sim10^{44}\,
\beta_{\rm rec,-1}f_{l,1}^{2}M_{\rm BH,7}\dot{m}_{-1.5}
\Phi_{\rm BH,1.7}^{2}x_{\rm rec,0.7}^{-2}\,
\mathrm{erg\,s^{-1}},&
\label{eq:L_rec}
\end{aligned}
\end{equation}
where $l_{\rm rec}=f_lr_g$ is the characteristic size of the reconnection region, $f_l$ is a dimensionless parameter, $\beta_{\rm rec}$ is the reconnection rate, and $x_{\rm rec}=r_{\rm rec}/r_g$.
Here we adopt the magnetic field strength at the BH horizon $B_H=(\dot{M}c\,\Phi_{\rm BH}^{2}/4\pi^{2}r_g^{2})^{1/2}$.

In radiative magnetic reconnection, particle acceleration is limited by synchrotron energy losses 
\citep{Uzdensky2011,Chernoglazov2023,Sironi2025}.
Balancing the electric force and the synchrotron drag force, 
$eE_{\rm rec}=\sigma_T B^2\gamma_{\rm syn}^2/(4\pi)$, 
we obtain the synchrotron-limited Lorentz factor as
$\gamma_{\rm syn}\sim10^5\,M_{\rm BH,7}^{1/4}
\dot{m}_{-1.5}^{-1/4}\Phi_{\rm BH,1.7}^{-1/2}
\beta_{\rm rec,-1}^{1/2}x_{\rm rec,0.7}^{1/2}$,
where $E_{\rm rec}\approx\beta_{\rm rec}B$ is the reconnection 
electric field and $\sigma_T$ is the Thomson cross section.
For particles accelerated to $\gamma_e\sim\gamma_{\rm syn}$, 
the maximum energy of synchrotron photons is estimated to be 
$\varepsilon_{\gamma,\max}\simeq16\,\beta_{\rm rec,-1}\,
\mathrm{MeV}$.
For the parameters considered here, the synchrotron cooling time 
of the radiating high-energy particles, 
$t_{\rm syn}=6\pi m_ec/(\sigma_T B^2\gamma_e)$, is much shorter 
than the dynamical time $t_{\rm dyn}=l_{\rm rec}/c$.
Therefore, most of the dissipated magnetic energy is converted 
into synchrotron radiation energy, yielding $L_{\rm syn}\approx L_{\rm rec}$.

Figure~\ref{fig:SED} shows the predicted spectral energy distribution (SED) of synchrotron emission during the flux eruption, calculated using the analytical approach of \citet{Hakobyan2023}. The observed flux is evaluated assuming a source redshift of $z=0.04$, with the corresponding luminosity indicated on the right axis.
The predicted synchrotron flux can reach the detection sensitivities of the Vera C. Rubin Observatory (Rubin), the {\it Chandra} X-ray Observatory (Chandra), and the All-sky Medium Energy Gamma-ray Observatory (AMEGO), suggesting that flares 
associated with the MAD state may be detectable.

An interesting candidate for testing our scenario is AT~2019teq, 
which is included in our radio sample in Section~\ref{sec:radio}. Recently, \citet{Berger2026} reported tentative evidence for a quasi-periodic oscillation in the X-ray light curve with a period of $\sim10^3\,{\rm s}$ associated with the soft-to-hard state transition. Interestingly, the observed recurrence time and duration of 
the X-ray flares are of the same order of magnitude as the 
characteristic timescales of magnetic flux cycles and flux 
eruptions in the MAD state, respectively. 
Furthermore, the observed peak X-ray luminosity of 
$\sim10^{43}\,{\rm erg\,s^{-1}}$ is comparable to 
that predicted for magnetic flux eruptions, making this event a promising source for testing our proposed scenario.
Future multiwavelength observations of other TDEs exhibiting 
delayed radio flares could test our jet formation scenario by 
examining whether the observed variability and emission 
properties are associated with the MAD state.

\section{Summary \& Discussion} 
\label{sec:discussion}

\begin{figure}
\centering
\includegraphics[width=0.45\textwidth]{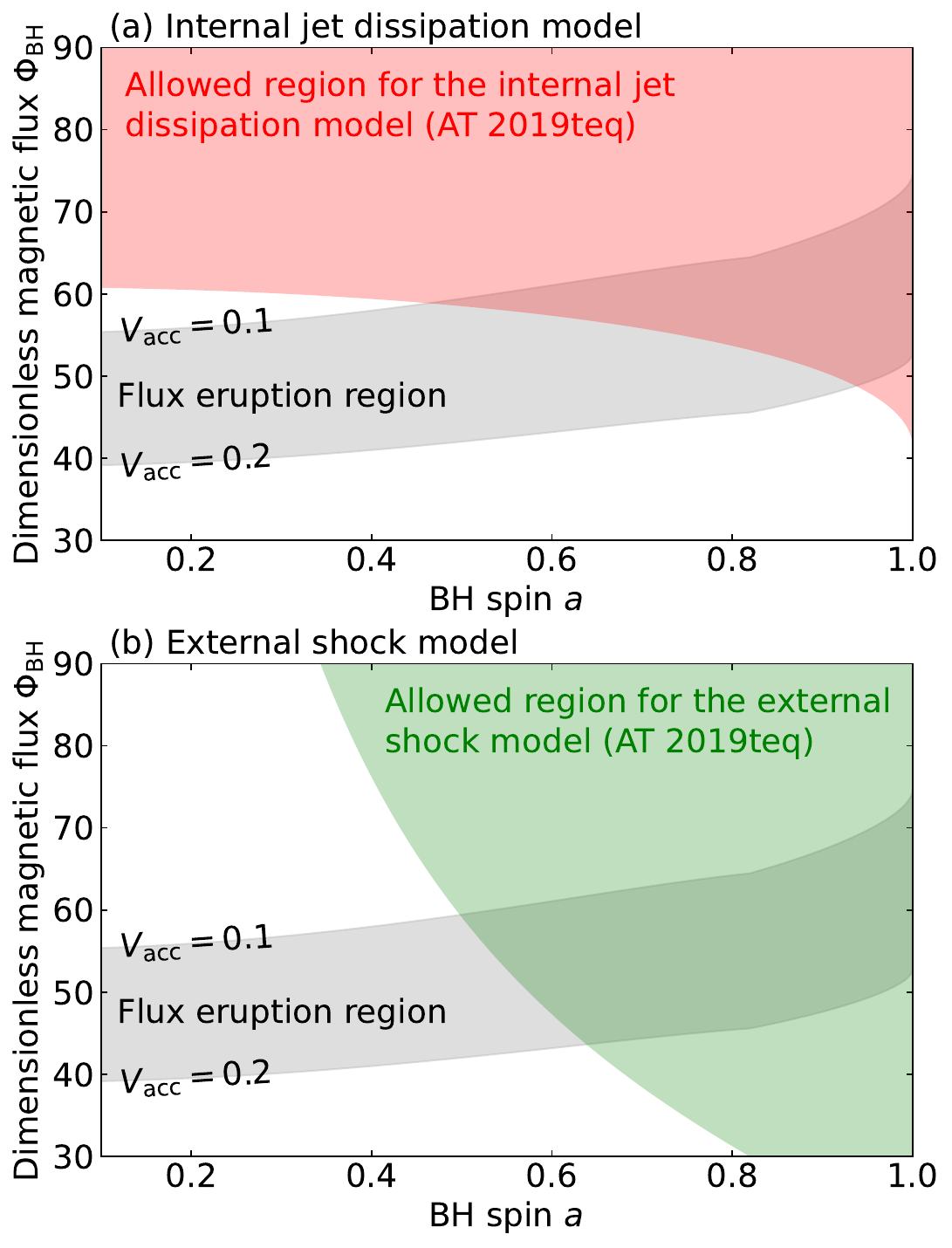}
\vspace{-0.35cm}
\caption{Demonstration of our method for constraining BH spins, applied to AT~2019teq. The gray shaded region shows that magnetic flux eruptions are allowed to occur for accretion 
velocities of $V_{\rm acc}=0.1$--$0.2c$ (see Appendix~\ref{Appendix:FLux_Eruption}).
The red and green shaded regions show that the observed late-time radio luminosity 
can be reproduced by the internal jet dissipation (panel (a)) and 
external shock models (panel (b)), respectively. The corresponding efficiency parameters are $f_{\rm rad}\lesssim 1$ in panel (a), and $f_{\rm radio}\lesssim10^{-4}$ in panel (b).
} 
\label{fig:spin}
\end{figure}

We have shown that late-time radio emission in TDEs can be explained by BZ jets launched in the MAD state following the transition to a hot accretion flow. 
In this state, quasi-periodic magnetic flux eruptions can produce detectable multiwavelength flares. 
Future multiwavelength observations of this late-time activity could test the BZ jet scenario, and probe the physical connection between accretion state transition and jet formation with broader implications for other BH jet systems.

Combining observations of late-time radio emission and multiwavelength flares associated with magnetic flux eruptions in MADs may allow us 
to constrain BH spins. For a given observed radio luminosity, the magnetic flux required 
to reproduce the observations can be obtained as a function of BH spin using Equation~\eqref{eq:Lnu} or \eqref{eq:external}. 
The required magnetic flux increases with decreasing BH spin. 
In contrast, our analytical results in Appendix~\ref{Appendix:FLux_Eruption} 
show that the critical magnetic flux for the onset of flux eruptions 
increases with increasing BH spin (see Equation~\eqref{eq:critical_PhiBH}). 
Thus, the intersection of these two relations provides simultaneous constraints on the BH spin and magnetic flux.
Figure~\ref{fig:spin} demonstrates our BH spin constraining method for AT~2019teq.
The gray shaded region shows the parameter space where 
magnetic flux eruptions are allowed to occur for accretion 
velocities of $V_{\rm acc}=0.1$--$0.2c$, motivated by recent 
general relativistic particle-in-cell (GRPIC) and general 
relativistic magnetohydrodynamic (GRMHD) simulations 
\citep{Figueiredo2026,Zhou2026}
(see Appendix~\ref{Appendix:FLux_Eruption} for further details).
The red and green shaded show the parameter regions where the observed late-time radio luminosity 
can be reproduced by the internal jet dissipation and 
external shock models, respectively.
In the overlapping regions, both the late-time radio emission 
and multiwavelength flares can be explained simultaneously.
For AT~2019teq, we obtain a lower limit on the BH spin of 
$a\gtrsim0.5$ for both models.
This result suggests that multiwavelength observations of 
late-time TDE activity could provide a new way to constrain BH spins.

\begin{acknowledgements}

R.O. was supported by the Graduate Program on Physics for the Universe (GP-PU).
This research was partially supported by JSPS KAKENHI Grant No.~25KJ0010 (Y.S.).

\end{acknowledgements}

\begin{contribution}
The authors contributed equally to this work.
\end{contribution}

\appendix

\section{Data references}
\label{sec:ref}

The radio luminosities and BH masses adopted in this work are collected from the literature. 
The corresponding references for each TDE are summarized in Table~\ref{tab:reference}.

\begin{table}[h]
\centering
\caption{Literature sources of the radio luminosities and BH masses used in this work.}
\label{tab:reference}
\begin{tabular}{lll}
\hline\hline
TDE & Radio Luminosity & BH mass \\
\hline
ASASSN-14ae & \citet{Cendes2023} & \citet{Mummery2024} \\
ASASSN-15oi & \citet{Horesh2021} & \citet{Mummery2024} \\
PS16dtm & \citet{Cendes2023} & \citet{Ramsden2022} \\
AT~2018hco & \citet{Cendes2023} & \citet{Mummery2024} \\
AT~2018hyz & \citet{Cendes2023} & \citet{Mummery2024} \\
AT~2018zr & \citet{Cendes2023} & \citet{Mummery2024} \\
ASASSN-19bt & \citet{Christy2024} & \citet{Holoien2019} \\
AT~2019dsg & \citet{Cendes2023} & \citet{Mummery2024} \\
AT~2019ehz & \citet{Cendes2023} & \citet{Mummery2024} \\
AT~2019eve & \citet{Cendes2023} & \citet{Ramsden2022} \\
AT~2019teq & \citet{Cendes2023} & \citet{Mummery2024} \\
AT~2020pj & \citet{Cendes2023} & \citet{Mummery2024} \\
AT~2020vwl & \citet{Cendes2023} & \citet{Goodwin:2024cyg}\\
\hline
\end{tabular}
\end{table}

\section{Electrodynamics in Kerr Spacetime}
\label{Appendix:Kerr Spacetime}

Throughout this Appendix, we adopt the units $GM_{\rm BH}=c=1$ (so that $r_g=GM_{\rm BH}/c^2=1$). In Kerr–Schild coordinates $x^{\mu}=(t,r,\theta,\varphi)$, the Kerr metric can be written as \citep{Komissarov2004}
\begin{equation}
ds^2=g_{tt}\,dt^2+2g_{t\varphi}\,dtd\varphi +2g_{tr}\,dtdr+g_{rr}\,dr^2
+g_{\theta\theta}\,d\theta^2+g_{\varphi\varphi}\,d\varphi^2+2g_{r\varphi}\,drd\varphi.
\end{equation}
Notably, the metric contains off-diagonal components $t\varphi$, $tr$, and $r\varphi$. The nonzero metric components are given by
\begin{equation}
\begin{aligned}
&g_{tt}=z-1,\:\:\:\:\:g_{t\varphi}=-az\sin^2{\theta},\:\:\:\:\:g_{tr}=z,\:\:\:\:\:g_{rr}=1+z,&\\
&g_{\theta\theta}=\rho^2,\:\:\:\:\:g_{\varphi\varphi}=\Sigma\sin^2{\theta}/\rho^2,\:\:\:\:\: g_{r\varphi}=-a\sin^2{\theta}(1+z),&
\end{aligned}
\end{equation}
where
\begin{equation}
\begin{aligned}
&\rho^2=r^2+a^2\cos^2{\theta},\:\:\:\:\:z=2r/\rho^2,&\\
&\Sigma=(r^2+a^2)^2-a^2\Delta\sin^2{\theta},\:\:\:\:\: \Delta=r^2+a^2-2r.&
\end{aligned}
\end{equation}
The lapse function is $\alpha=1/\sqrt{1+z}$; the components of the shift vector are $\beta^r = z/(1+z)$ and $\beta^{\theta}=\beta^{\varphi}=0$. The spatial metric $\gamma_{ij}$ describes the geometry of a spatial slice at constant $t$, and it is simply $\gamma_{ij}=g_{ij}$. The determinants of $\gamma_{ij}$ and $g_{ij}$ are $\gamma$ and $g$, respectively. They are related through $\sqrt{-g}=\alpha\sqrt{\gamma}=\rho^2\sin{\theta}$.
The Kerr spacetime admits two Killing vectors associated with stationarity and axisymmetry, 
\begin{equation}
    \xi^{\mu}_{(t)}=(1,0,0,0), \quad \xi^{\mu}_{(\varphi)}=(0,0,0,1).
\end{equation}

In Kerr--Schild coordinates, the four-velocity of an observer whose worldline is normal to hypersurfaces of constant $t$ is given by
\begin{equation}
    n^{\mu}=\left(\frac{1}{\alpha},-\frac{\beta^{r}}{\alpha},0,0\right), 
    \qquad 
    n_{\mu}=(-\alpha,0,0,0).
\end{equation}
This observer is referred to as a zero-angular-momentum observer (ZAMO), since $n_{\mu}\xi^{\mu}_{(\varphi)}=0$.
The ZAMO has a local orthonormal basis,
\begin{equation}
    w^{({t})}=\alpha\: dt,\quad w^{({r})}=\mathcal{A}\:(dr+\beta^rdt),\quad w^{({\theta})}=\sqrt{\gamma_{\theta\theta}}\: d\theta, \quad w^{({\varphi})}=\sqrt{\gamma_{\varphi\varphi}}\:\left[d\varphi+\frac{\gamma_{r\varphi}}{\gamma_{\varphi\varphi}}(dr+\beta^r dt)\right],
\end{equation}
where $\mathcal{A}=\sqrt{\gamma_{rr}-{\gamma_{r\varphi}^2}/{\gamma_{\varphi\varphi}}}$. Physical quantities expressed in the ZAMO orthonormal basis are denoted by a hat, e.g., $A^{\hat{\mu}}$ or $\hat{A}$.

The covariant Maxwell equations
$\nabla_{\nu}F^{\mu\nu}=4\pi I^{\mu}$, 
$\nabla_{\nu}{}^{*}F^{\mu\nu}=0$ 
can be reduced by introducing the four vectors
$D^{\mu}=n_{\nu}F^{\mu\nu}$,
$B^{\mu}=-n_{\nu}{}^{*}F^{\mu\nu}$,
$E_{\mu}=\xi_{(t)}^{\nu}F_{\mu\nu}$, and
$H_{\mu}=-\xi_{(t)}^{\nu}{}^{*}F_{\mu\nu}$ to \cite{Laudau1975,Komissarov2004} 
\begin{equation}
    \nabla \cdot \bm{B}=0,\quad\frac{\partial \bm{B}}{\partial t}+\nabla \times \bm{E}=0, \label{maxwell eq1}
\end{equation}
\begin{equation}
    \nabla \cdot \bm{D}=4\pi \rho_e,\quad -\frac{\partial \bm{D}}{\partial t}+\nabla \times \bm{H}=4\pi \bm{J}, \label{maxwell eq2}
\end{equation}
where $\rho_e=-I^{\mu}n_{\mu}$ and $J^{\mu}=(\xi_{(t)}^{\mu}I^{\nu}-\xi_{(t)}^{\nu}I^{\mu})n_{\nu}$. $\nabla \cdot \bm{A}$ and $\nabla \times \bm{A}$ denote $(1/\sqrt{\gamma})\partial_{i}(\sqrt{\gamma}A^{i})$ and $(1/\sqrt{\gamma})\varepsilon^{ijk}\partial_{j}A_k$, and $\varepsilon^{ijk}$ is the Levi-Civita pseudo-tensor. $\bm D$ and $\bm B$ are the electric and magnetic fields measured by ZAMO, while $\bm E$ and $\bm H$ are those in the coordinate basis, and they have constitutive relations,
\begin{equation}
    \bm{E}=\alpha\bm{D}-\Omega\bm{m}\times \bm{B},\quad\bm{H}=\alpha \bm{B}+\Omega \bm{m}\times \bm{D}, \label{dual relation}
\end{equation}
where $\bm{m}=\partial_{\varphi}$.

\

\section{Critical Condition for Magnetic Flux Eruptions around Kerr BHs}
\label{Appendix:FLux_Eruption}

Recently, \citet{Figueiredo2026} performed two-dimensional GRPIC simulations of Bondi accretion onto a Schwarzschild BH and demonstrated the occurrence of large-scale magnetic flux eruptions mediated by magnetic reconnection in MAD states, as also reported in recent high resolution GRMHD simulations \citep{Ripperda2022,Sridhar2025,Chow2026}. Furthermore, based on their PIC simulation results, \citet{Figueiredo2026} analytically derived the critical magnetic flux near the BH at which large-scale magnetic flux eruptions occur in Schwarzschild spacetime. In this Appendix, we extend the analytical treatment of \citet{Figueiredo2026} from Schwarzschild to Kerr spacetime and derive the critical magnetic flux near the BH required to trigger large-scale magnetic flux eruptions.

The accumulation of magnetic flux near the BH compresses the inner accretion disk into a thin layer, leading to magnetic reconnection at the equatorial plane. As magnetic flux continues to accumulate near the BH, the magnetic tension exerted by the reconnected field lines eventually overcomes the gravitational force, triggering a large-scale reconnection-mediated magnetic flux eruption accompanied by a high-energy flare (see Section~\ref{sec:multi}). The critical magnetic flux for the onset of such eruptions is determined by the balance between the gravitational force and the magnetic tension at the equatorial plane. In the following analysis, we restrict our attention to the vicinity of the equatorial plane ($\theta \simeq \pi/2$).

ZAMOs measure a gravitational pull on the plasma of
\begin{equation}
    f^{(G)}_{\mu} = \hat{\rho}n^{\nu}\nabla_{\nu}n_{\mu}=\hat{\rho}\partial_{\mu}\ln{\alpha},
    \label{eq:gravity}
\end{equation}
where $\hat{\rho}$ is the mass density measured by ZAMO. The expression for the Lorentz force mediated by magnetic reconnection measured by ZAMOs is
\begin{equation}
    f^{(L)}_r = ({\bm{j}}_{\rm ZAMO}\times{\bm{B}})_r=-\sqrt{\gamma}\frac{J^{\varphi}}{\alpha}B^{\theta},
\label{eq:Lorentz_force}
\end{equation}
where $\bm{j}_{\rm ZAMO}=(\bm{J}-\rho_e\bm{\beta})/\alpha$ is the electric current density measured by ZAMO. Here, $J^{\varphi}$ is the electric current within the reconnection current sheet, and $B^{\theta}$ is the magnetic field component associated with the reconnected field lines.
The current $J^{\varphi}$ is determined by the upstream magnetic field through Ampère's law and can be expressed as
\begin{equation}
J^{\varphi}
= \frac{1}{4\pi}(\nabla\times\bm{H})^{\varphi}
= -\frac{1}{4\pi\sqrt{\gamma}}
\frac{\partial H_r}{\partial\theta}.
\label{eq:Ampere}
\end{equation}
In the vicinity of the reconnection current sheet, the upstream magnetic field reverses its sign over an angular width $\Delta\theta=\delta/r_X$, where $r_X$ is the radial position of the X-point and $\delta$ is the local half-thickness of the current sheet.
Plugging this into Equation~\eqref{eq:Ampere} can give
\begin{equation}
J^{\varphi}\approx\frac{1}{4\pi\sqrt{\gamma}}\frac{r_XH_r}{\delta}.
\label{eq:Jphi_component}
\end{equation}
$H_r$ is related to the upstream magnetic field components $B^r$ and $B^{\varphi}$ by
\begin{equation}
H_r = \alpha B_r=\alpha\left(\gamma_{rr}+\gamma_{r\varphi}\frac{B^{\varphi}}{B^{r}}\right)B^r=\alpha\left[\gamma_{rr}+\mathcal{A}\gamma_{r\varphi}\left(\frac{f_B}{\sqrt{\gamma_{\varphi\varphi}}}-\frac{\gamma_{r\varphi}}{\gamma_{\varphi\varphi}}\right)\right]B^r,
\label{eq:Hr_component}
\end{equation}
where we define $f_B$ as
\begin{equation}
    f_B\equiv\frac{B^{\hat\varphi}}{B^{\hat{r}}}=\frac{\sqrt{\gamma_{\varphi\varphi}}B^{\varphi}+{\gamma_{r\varphi}}B^r/\sqrt{\gamma_{\varphi\varphi}}}{\mathcal{A}B^r}.
\end{equation}
Note that for a non-spinning BH ($a=0$), no electromotive force is induced by the BH rotation and hence no toroidal magnetic field is generated in the BH magnetosphere, yielding $f_B=0$. To determine $f_B$, we need to give the magnetic field 
structure in the BH magnetosphere. 
We adopt the Blandford--Znajek split-monopole solution 
\citep{Blandford1977,Komissarov2004,Toma2025},
in which the magnetic field structure is characterized by 
the ratio $\Omega_{\rm F}/\Omega_{\rm H}$, where $\Omega_F$ is the angular velocity of magnetic field lines and $\Omega_{\rm H}=a/(2r_{\rm H})$ is the angular velocity of the horizon.

At the X-point, a vertical magnetic field component $B^{\theta}$ is created by the reconnection of the upstream magnetic field. Assuming Sweet–Parker-type magnetic reconnection, the reconnection rate $\beta_{\rm rec}$ is related to the $\theta$ component of the reconnected magnetic field and the $r$ and $\varphi$ components of the upstream magnetic field through
$\beta_{\rm rec}\approx
\left|{B^{\hat{\theta}}}
/{\sqrt{(B^{\hat r})^2+(B^{\hat\varphi})^2}}
\right|$.
Thus, $B^{\theta}$ can be approximated as
\begin{equation}
B^{\theta}\approx -\beta_{\rm rec}\sqrt{1+f_B^2}\frac{\mathcal{A}}{\sqrt{\gamma_{\theta\theta}}}B^{r}.
\label{eq:Btheta_component}
\end{equation}
Using Equations~\eqref{eq:gravity}, \eqref{eq:Lorentz_force}, \eqref{eq:Jphi_component}, \eqref{eq:Hr_component}, and \eqref{eq:Btheta_component}, 
balancing the gravitational and Lorentz forces gives
\begin{equation}
 \hat{\rho}\partial_{\mu}\ln{\alpha}=  \frac{r_X \beta_{\rm rec}}{4\pi \delta}\sqrt{1+f_B^2}\frac{\mathcal{A}}{\sqrt{\gamma_{\theta\theta}}}\left[\gamma_{rr}+\mathcal{A}\gamma_{r\varphi}\left(\frac{f_B}{\sqrt{\gamma_{\varphi\varphi}}}-\frac{\gamma_{r\varphi}}{\gamma_{\varphi\varphi}}\right)\right]\left(B^{r}\right)^2.
\end{equation}
The magnetic flux and mass accretion rate through the event horizon are
\begin{eqnarray}
    \phi_{\rm BH}&=&2\pi \int_{0}^{\pi/2}B^{r}\sqrt{\gamma}\;d\theta, \label{eq:flux}\\
    \dot{M}&=&-2\pi\int_{\pi/2-\Delta\theta}^{\pi/2+\Delta\theta}\rho_m u^{r}\sqrt{-g}\;d\theta \label{eq:accretion rate},
\end{eqnarray}
where $\rho_m$ is the mass density measured by the fluid frame. From Equations~\eqref{eq:flux} and \eqref{eq:accretion rate}, we approximate $B^r\approx\alpha\Phi_H/(2\pi\rho^2)$ and $\dot{M}\approx \hat{\rho}V_{\rm acc}4\pi\rho^2\delta/(r_X\alpha)$. In this manner, we can obtain the critical magnetic flux value as
\begin{equation}
    \Phi_{\rm BH}=\frac{\phi_{\rm BH}}{\sqrt{\dot{M}}}\approx\frac{2\pi\rho}{\sqrt{\alpha}} \frac{\gamma_{\theta\theta}^{1/4}}{\mathcal{A}^{1/2}}(1+f_B^2)^{-1/4}\sqrt{\frac{\partial_r\ln\alpha}{V_{\rm acc}\beta_{\rm rec}}}\left[\gamma_{rr}+\mathcal{A}\gamma_{r\varphi}\left(\frac{f_B}{\sqrt{\gamma_{\varphi\varphi}}}-\frac{\gamma_{r\varphi}}{\gamma_{\varphi\varphi}}\right)\right]^{-1/2}.
    \label{eq:critical_PhiBH}
\end{equation}
Figure~\ref{fig:spin} shows the spin dependence of the critical magnetic flux for the onset of flux eruptions, calculated from Equation~\eqref{eq:critical_PhiBH} for $\Omega_F/\Omega_H=0.15$, $r_X= 2.5\,r_g$, $\beta_{\rm rec}=0.1$, and $V_{\rm acc}=0.1$--$0.2\,c$.
These parameter values are motivated by those found 
during magnetic flux eruptions in recent high-resolution simulations 
\citep{Ripperda2022,Kimura2022,Figueiredo2026,Zhou2026,
Oikawa2026a,Mehlhaff2026}. The critical flux increases with spin, indicating that $\Phi_{\rm BH}$ can accumulate on the horizon of a faster-spinning BH.

\bibliography{sample701}{}
\bibliographystyle{aasjournalv7}

\end{document}